\documentclass[9pt,conference]{IEEEtran}
\IEEEoverridecommandlockouts

\def\BibTeX{{\rm B\kern-.05em{\sc i\kern-.025em b}\kern-.08em
    T\kern-.1667em\lower.7ex\hbox{E}\kern-.125emX}}
    
\AtBeginDocument{%
  \providecommand\BibTeX{{%
    Bib\TeX}}}
    
\usepackage[utf8]{inputenc} %
\usepackage[T1]{fontenc}    %

\usepackage[normalem]{ulem}
\usepackage{pifont}
\usepackage{xcolor}         %
\usepackage{booktabs}
\usepackage{hyperref}
\hypersetup{colorlinks,
    linkcolor=red,citecolor=citecolor,urlcolor=blue}
\usepackage{algorithm}
\usepackage{graphicx}
\usepackage{threeparttable}
\usepackage{multirow}
\usepackage{amsmath}
\usepackage{bm}
\usepackage{bbm}
\usepackage{amsfonts}
\usepackage{amsthm}
\usepackage[]{algpseudocode}
\usepackage{enumitem} %
\usepackage{colortbl}
\usepackage{graphicx}
\usepackage{subcaption}

\usepackage{wrapfig}

\usepackage{xspace}

\definecolor{citecolor}{RGB}{34,139,34}
\definecolor{mydarkblue}{rgb}{0,0.08,1}
\definecolor{mydarkgreen}{rgb}{0.02,0.6,0.02}
\definecolor{mydarkred}{rgb}{0.8,0.02,0.02}
\definecolor{mydarkorange}{rgb}{0.40,0.2,0.02}
\definecolor{mypurple}{RGB}{111,0,255}
\definecolor{myred}{rgb}{1.0,0.0,0.0}
\definecolor{mygold}{rgb}{0.75,0.6,0.12}
\definecolor{myblue}{rgb}{0,0.2,0.8}
\definecolor{mydarkgray}{rgb}{0.,0.2,0.2}

\definecolor{lightred}{RGB}{255,235,235}
\definecolor{lightgreen}{RGB}{235,255,235}
\definecolor{lightblue}{RGB}{235,235,255}
\definecolor{lightcyan}{RGB}{235,255,255}
\definecolor{lightmagenta}{RGB}{255,235,255}
\definecolor{lightyellow}{RGB}{255,255,235}

\definecolor{qxkcolor}{RGB}{215,235,255}
\definecolor{softmaxcolor}{RGB}{230,235,255}
\definecolor{probxvcolor}{RGB}{255,255,235}

\definecolor{topkcolor}{RGB}{255,235,235}
\definecolor{zecolor}{RGB}{255,255,235}
\definecolor{dynacolor}{RGB}{235,255,255}

\definecolor{reviewcolor}{RGB}{0,0,200}

\theoremstyle{plain}

\theoremstyle{definition}

\algdef{SE}[DOWHILE]{Do}{doWhile}{\algorithmicdo}[1]{\algorithmicwhile\ #1}%

\newcommand{\squishlist}{
 \begin{list}{$\bullet$}
  { \setlength{\itemsep}{0pt}
     \setlength{\parsep}{3pt}
     \setlength{\topsep}{3pt}
     \setlength{\partopsep}{0pt}
     \setlength{\leftmargin}{1.5em}
     \setlength{\labelwidth}{1em}
     \setlength{\labelsep}{0.5em} } }

\newcommand{\squishend}{
  \end{list}  }

\newcommand{\name}{\texttt{PHORGE}\xspace}

\graphicspath{{./figs/}}
\usepackage{footnote}

\usepackage{geometry}
\usepackage{tabularx,booktabs}
\newcolumntype{L}[1]{>{\raggedright\arraybackslash}p{#1}}
\newcolumntype{C}[1]{>{\centering\arraybackslash}p{#1}}
\newcolumntype{R}[1]{>{\raggedleft\arraybackslash}p{#1}}
\newcolumntype{Y}{>{\centering\arraybackslash}X}

\begin{document}

\expandafter\def\expandafter\normalsize\expandafter{%
    \normalsize%
    \setlength\abovedisplayskip{0pt}%
    \setlength\belowdisplayskip{8pt}%
    \setlength\abovedisplayshortskip{-8pt}%
    \setlength\belowdisplayshortskip{2pt}%
}

\pagestyle{plain} %

\newcommand*{\affaddr}[1]{#1} %
\newcommand*{\affmark}[1][*]{\textsuperscript{#1}}

\title{
PHORGE: Specification-Driven Inverse Routing Synthesis for Photonic Integrated Circuits
}

\author{
Hongjian Zhou\textsuperscript{1},
Haoyu Yang\textsuperscript{3},
Nicholas Gangi\textsuperscript{2},
Joaquin Matres\textsuperscript{4},
Rena Huang\textsuperscript{2},
Jiaqi Gu\textsuperscript{1,$\dagger$}\\
\textsuperscript{1}Arizona State University \quad
\textsuperscript{2}Rensselaer Polytechnic Institute \quad
\textsuperscript{3}NVIDIA Corporation \quad
\textsuperscript{4}GDSFactory \\
\textsuperscript{$\dagger$}jiaqigu@asu.edu
}

\maketitle
\begin{abstract}
\label{abstract}
Routing in photonic integrated circuits (PICs) does more than establish connectivity: routed waveguides contribute phase, delay, loss, dispersion, and reflection that collectively determine the end-to-end circuit response.
Yet existing PIC routing remains largely connectivity-first and geometry-centric, relying on local path-level surrogates that neither capture complete circuit interactions nor provide scalable global synthesis capability.
We present \name, a specification-driven inverse routing synthesis framework that reformulates photonic routing from geometric path construction into physical synthesis toward prescribed circuit behavior.
To make this globally coupled mixed discrete-continuous problem tractable, \name combines constructive routing synthesis with differentiable inverse routing refinement, first generating a legal, specification-informed routing initialization and then jointly refining the routing against the end-to-end post-layout circuit response.
Across diverse 2D/3D large-scale PIC benchmarks, PHORGE achieves a $61.3\times$ reduction in power-normalized end-to-end circuit-response error over path-length matching routing, while maintaining zero design-rule violations and a path-level RMS phase error of only $1.07^\circ$.
We further demonstrate a fabrication-aware use case in which reserved routing degrees of freedom passively compensate fabrication-induced response errors.
\name demonstrates that routing geometry can serve as a controllable physical synthesis resource for scalable, functionally faithful PIC physical design.
We will open-source the code upon acceptance.

\end{abstract}

\section{Introduction}
\label{sec:Introduction}
Photonic integrated circuits (PICs) are emerging as a key technology for high-bandwidth communication, energy-efficient computing, sensing, and quantum information processing.
As PICs advance toward very-large-scale photonic integration (VLPI), manually translating complex circuits into manufacturable, high-performance layouts becomes untenable, making scalable electronic-photonic design automation (EPDA) essential.
Importantly, EPDA needs to move beyond design-rule-compliant layout generation because physical implementation directly determines circuit functionality.

Waveguide routing sits at the center of this challenge.
In PICs, \emph{routing is part of functionality}: optical paths contribute phase, delay, loss, dispersion, and reflection through their physical geometry.
These effects are critical in coherent and resonant systems, including optical filters, photonic computing cores, and optical phased arrays, where routing deviations perturb interference and accumulate across circuit stages~\cite{JLT_banerjee2023characterizing, ISSCC_chung202119}.
Although active tuning can compensate for some mismatch, its power and calibration overhead make precise passive routing essential~\cite{ISSCC_chung202119, DAC_zhou2026end, NATURE_xu2022self}.
Achieving such fidelity still requires manual coordination of path lengths, bends, detours, and symmetry through repeated layout-simulation iterations, which becomes impractical at scale~\cite{PICPR_ICCAD_zhou2025apollo}.
Automated routing must therefore advance beyond legal connectivity toward \emph{physical interconnect synthesis that faithfully realizes the intended circuit behavior}.

\begin{figure*}[!t]
  \centering
  \subfloat[]{\includegraphics[width=0.41\textwidth]{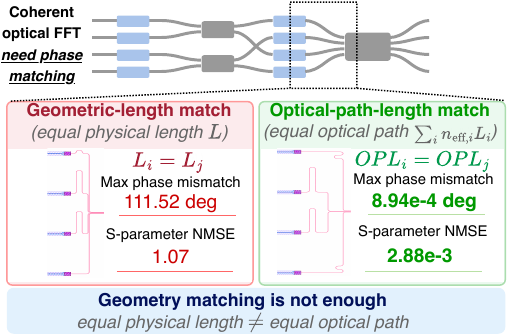}
  \label{fig:Motivation_a}}
  \hspace{20pt}
   \subfloat[]{\includegraphics[width=0.41\textwidth]{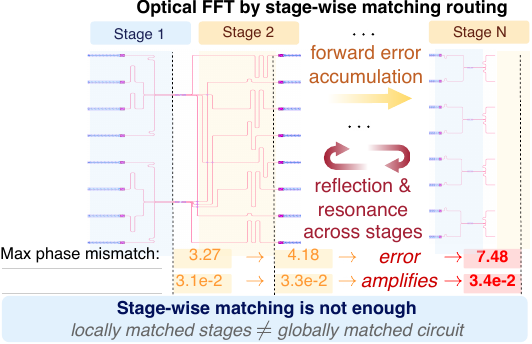}
   \label{fig:Motivation_b}}
  \vspace{-5pt}
  \caption{Motivation for specification-driven routing synthesis. 
  (a) Geometric-length matching does not guarantee matched optical response.  
  (b) Stage-wise matching can fail to preserve the circuit response due to error accumulation and bidirectional interaction.
  }
  \label{fig:Mot}
  \vspace{-5pt}
\end{figure*}

Despite this intrinsic coupling, existing PIC routing largely retains a \emph{connectivity-first, geometry-centric} paradigm.
Early methods primarily construct legal optical paths while optimizing geometric and layout objectives such as waveguide length, bend and crossing counts, congestion, and estimated insertion loss~\cite{PICPR_ICCAD_chuang2021chip, PICPR_ICCAD_wu2025constraints, PICPR_DATE_wu2025automatic}.
Yet four fundamental gaps remain.
\ding{202}~\textbf{Geometry-to-physics gap:}
Geometric or simplified path-level quantities cannot fully capture the actual optical response arising from heterogeneous waveguides, dispersion, bends, crossings, vias, and transitions.
In Fig.~\ref{fig:Motivation_a}, even geometrically matched paths can exhibit substantially different phase responses.
\ding{203}~\textbf{Net-to-circuit gap:}
Independently satisfying local path constraints does not guarantee the desired end-to-end response, as routed paths interact through interference, reflection, and resonance, particularly in resonant, grating-assisted, and inverse-designed structures where bidirectional propagation can be intrinsic.
Figure~\ref{fig:Motivation_b} shows how locally matched stages can still yield a mismatched circuit response.
\ding{204}~\textbf{Local-to-global synthesis gap:}
Circuit-response routing is a globally coupled, mixed discrete-continuous, and highly nonconvex problem, whereas route-first, post-process-later approaches reduce it to sequential path search followed by heuristic per-net correction, providing neither global resource planning nor scalable circuit-level co-optimization.
\ding{205}~\textbf{Pre-fab-to-fabricated gap:}
Routing is typically closed against the designed post-layout response, while residual fabrication-induced device errors can still perturb the realized circuit behavior even after fabrication correction.
This raises a further opportunity: can routing degrees of freedom themselves provide passive circuit-level compensation for post-fab errors?

To bridge these gaps, we present \name, a \emph{specification-driven inverse routing synthesis} framework that advances PIC routing from net-by-net geometric construction toward circuit-response-driven physical synthesis.
Rather than treating circuit behavior as a consequence of routing, \name directly synthesizes physically legal routes toward prescribed circuit responses.
To make this globally coupled problem scalable, \name combines constructive routing with differentiable end-to-end circuit-response refinement, preserving continuous routing freedom for subsequent inverse synthesis.
Together, \name advances photonic routing from \emph{geometry to physics}, from \emph{individual nets to complete circuits}, and from \emph{local heuristic correction to globally coordinated inverse synthesis}.

Our main contributions are summarized as follows:
\begin{itemize}
    \item We introduce \textbf{specification-driven inverse routing synthesis}, a new PIC routing paradigm that directly synthesizes physically legal routing realizations from prescribed path- and circuit-level responses, moving beyond geometry-centric matching toward functional physical synthesis.
    \item We develop \textbf{constructive parametric routing synthesis} that jointly plans net-group topology, crossing arrays, and routing synthesis regions, and analytically constructs specification-informed detours while preserving continuous synthesis freedom.
    \item We develop \textbf{differentiable circuit-response-driven inverse routing synthesis} that differentiates through the end-to-end post-layout circuit response to jointly refine routing geometry toward end-to-end specifications.
    \item Extensive evaluations across 2D/3D PIC benchmarks show that \name achieves zero design-rule violations and reduces power-normalized circuit-response \(S_{\mathrm{NMSE}}\) by $61.3\times$ over path-length matching, while achieving a path-level RMS phase error of only $1.07^\circ$.
    A fabrication-aware study further shows that reserved routing degrees of freedom can compensate for fab-induced response errors, reducing the burden on active tuning.
\end{itemize}

\section{Preliminaries}
\label{sec:Preliminaries}

\begin{figure*}
    \centering
    \includegraphics[width=0.99\linewidth]{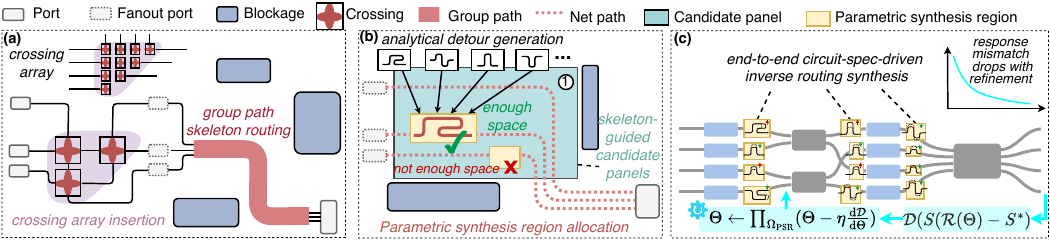}
    \vspace{-5pt}
    \caption{Overview of the proposed \name framework. (a) Crossing-array planning before routing, and net-group skeleton routing. (b) Parametric synthesis region allocation across skeleton-guided candidate panels. (c) Reflection-aware end-to-end inverse routing synthesis.}
    \label{fig:framework}
    \vspace{-5pt}
\end{figure*}

\subsection{PIC Waveguide Routing}
\label{sec:PICRouting}
Unlike Manhattan routing in electronic ICs, PIC routing requires curvilinear waveguides satisfying bending, spacing, port-orientation, and crossing constraints.
Recent automated routers employ curvy-aware A$^*$ search, crossing insertion, and design-rule handling to achieve scalable, near-DRC-clean routing~\cite{PICPR_ICCAD_wu2025constraints,PIC_PR_DAC_chuang2018planaronoc,PIC_PR_ICCAD_boos2013proton}.
However, these methods primarily optimize connectivity, legality, and insertion loss, while circuit functionality also depends on precise path symmetry, phase, delay, and optical-response relationships.
Bridging this \emph{automation-to-quality gap} requires routing optimization beyond geometric objectives toward circuit-level functional fidelity.

\subsection{Functional Constraints in PIC Routing}
\label{sec:Constraints}
Phase-sensitive PICs require path symmetry, phase/delay matching, and loss balancing to preserve coherent interference and circuit functionality~\cite{ICFPT_wang2025length,OPTICA_charles2012design,PICPR_ICCAD_chuang2021chip,PICPR_DATE_wu2025automatic,PICPR_ICCAD_wu2025constraints}.
Existing constraint-aware routers support length, loss, and multi-attribute matching, but remain fundamentally \emph{path-centric}, optimizing individual routes or matched groups rather than the complete circuit response.
Under bidirectional propagation, reflections and resonance couple optical paths, making local path matching insufficient to guarantee end-to-end circuit fidelity.

\subsection{Differentiable PIC S-Parameter Simulation}
The end-to-end PIC response involves bidirectional propagation, where reflections and multiple round trips couple optical paths through interference and resonance.
Each component $d$ is characterized by a wavelength-dependent scattering matrix $\mathbf{S}_d(\lambda)$, relating incident and scattered optical amplitudes as $\mathbf{b}_d=\mathbf{S}_d(\lambda)\mathbf{a}_d$.
Interconnecting these component models and solving the network equations yields the circuit-level response $\mathbf{S}_{\mathrm{ckt}}(\lambda)$, capturing global transmission, reflection, and interference effects~\cite{OPTICA_azhigulov2024enabling}.
Recent differentiable circuit simulators~\cite{LaporteSAX,DauntCirculax} enable efficient computation of circuit-response gradients with respect to physical parameters, allowing end-to-end circuit specifications to directly guide layout synthesis.

\section{Proposed Routing Synthesis Framework \name}
\label{Sec:method}

\subsection{Problem Formulation and Framework Overview}
Given a placed PIC with optical nets $\mathcal{N}=\{n_i\}_{i=1}^{N}$ and a target circuit response $\mathbf{S}^{*}$, \name seeks a design-rule-compliant routing solution $\mathcal{R}=\{R_i\}_{i=1}^{N}$ that realizes the prescribed functionality:
\begin{equation}
\label{eq:problem_formulation}
\underset{\mathcal{R}}{\arg\min}\;
\mathcal{D}\left(\mathbf{S}_{\mathrm{ckt}}(\mathcal{R}),\mathbf{S}^{*}\right),
\quad
\mathrm{s.t.}\;\mathcal{R}\in\Omega_{\mathrm{DRC}},
\end{equation}
where $\mathbf{S}_{\mathrm{ckt}}(\mathcal{R})$ is the post-layout circuit response, $\mathcal{D}$ measures response discrepancy, and $\Omega_{\mathrm{DRC}}$ denotes the legal routing space.
We use the schematic-level circuit response as $\mathbf{S}^{*}$ to preserve the intended functionality after physical routing.

Unlike conventional geometric routing objectives, Eq.~\eqref{eq:problem_formulation} directly targets the globally coupled optical response induced by routing geometry.
The problem is inherently \textbf{mixed discrete-continuous}: routing topology, crossing configurations, primitive selection, and synthesis-region placement involve discrete decisions, while waveguide geometry introduces continuous design variables that affect the circuit response through interference, reflection, and resonance.
Jointly optimizing these decisions against the complete circuit response is computationally challenging.
The \uline{key insight} of \name is to resolve discrete routing decisions while proactively preserving continuous geometric freedom for circuit-level functional synthesis.

Specifically, each route is decomposed into a fixed routing portion and a continuously parameterized synthesis region:
\begin{equation}
\label{eq:route_decomposition}
R_i(\boldsymbol{\theta}_i)
=
R_i^{\mathrm{disc}}
\oplus
R_i^{\mathrm{para}}(\boldsymbol{\theta}_i),
\end{equation}
where $\oplus$ denotes the concatenation of connected waveguide segments.
$R_i^{\mathrm{disc}}$ is the path geometry established through discrete routing, while $R_i^{\mathrm{para}}(\boldsymbol{\theta}_i)$ is a parametric waveguide segment within a reserved Parametric Synthesis Region (PSR).
Constructive synthesis selects the parametric detour pattern and PSR placement, while $\boldsymbol{\theta}_i$ controls continuous geometric adjustments within the selected structure.

In Fig.~\ref{fig:framework}, \name combines two stages.
\emph{Constructive routing synthesis} coordinates group-level topology, crossing array planning, and parametric synthesis region allocation to generate a legal, specification-informed routing initialization.
\emph{Differentiable inverse routing synthesis} then jointly refines the reserved geometric parameters against the end-to-end post-layout circuit response.

\subsection{Constructive Parametric Routing Synthesis}
\label{sec:Constructive}

Constructive synthesis generates a legal routing initialization $\mathcal{R}^{0}$ while preserving sufficient geometric freedom for subsequent inverse refinement.
To avoid circuit-level optimization during routing construction, \name uses stage-wise forward-transmission targets $\{T_{k,j}^{*}\}$ for correlated nets $n_{k,j}$ in routing groups $\mathcal{G}_k$.
These targets encode local phase, delay, or transmission requirements and provide tractable guidance for initial path synthesis.

Constructive synthesis seeks a DRC-legal, specification-informed routing initialization $\mathcal{R}^{0}$ while preserving continuous geometric freedom for subsequent inverse refinement.
In pre-routing PIC schematics, Devices are typically connected with ideal connections with zero phase shift and insertion loss.
To preserve these ideal connection relationships after routing, \name organizes correlated nets into groups $\mathcal{G}_k=\{n_{k,j}\}_{j=1}^{N_k}$ and assigns stage-wise forward-transmission targets $T_{k,j}^{*}(\lambda)$ that enforce equal-phase matching within each group.
These tractable local targets guide initial path synthesis without requiring globally coupled circuit optimization during routing construction.

\subsubsection{Net-Group Skeleton Routing and Crossing Array Planning}
\label{sec:Skeleton}

Conventional net-by-net routing commits geometry sequentially, potentially consuming critical synthesis space and creating crossing conflicts before correlated nets are considered.
\name instead plans shared routing topology and crossing resources at the group level before detailed routing.
For each group, we construct a coarse routing skeleton using representative source and destination ports and an enlarged-width A$^*$ search.
The skeleton provides \emph{soft spatial look-ahead/hints} for routing-resource allocation without restricting individual nets to a fixed corridor.
Guided by this skeleton, \name derives provisional, port-aligned routing tracks for individual nets, which provide the geometric basis for estimating optical path requirements and identifying accessible synthesis regions.

For topologically required waveguide crossings, \name performs lightweight channel-based greedy routing~\cite{condrat2013crossing} to estimate group-level crossing locations.
These crossings are jointly compacted into a structured array that minimizes footprint while satisfying crossing spacing and port-access constraints (Fig.~\ref{fig:framework}(a)).
Once the array is fixed, its internal connections are constructed directly, and the remaining connections are completed using \emph{crossing-free, curvy-aware A$^*$ routing}~\cite{PICPR_TCAD_zhou2025lidar}.
This group-level planning resolves crossing decisions before individual path construction, reducing routing conflicts and preserving contiguous space for subsequent parametric synthesis.

\subsubsection{Skeleton-Guided Parametric Synthesis Region Planning}
\label{sec:PSR}
\label{sec:analytical_path}

Conventional route-first approaches search for compensation space only after detailed routing, when available whitespace may already be fragmented or consumed.
\name instead treats \emph{geometric synthesis freedom as a first-class routing resource}, proactively reserving space for functional synthesis before detailed routing commits the layout.

\noindent\textbf{Skeleton-Guided Candidate Panel Construction.}
A key observation is that \emph{not all whitespace is equally useful for functional synthesis}: a synthesis region must be accessible to the expected route and compatible with its topology.
\name exploits the group-level routing skeleton $\mathcal{K}_k$ to identify such regions.
For each skeleton segment $\boldsymbol{\kappa}_k^m$, we expand it laterally and longitudinally toward surrounding obstacles to generate a candidate panel $\mathcal{Q}_k^m$, as illustrated in Fig.~\ref{fig:framework}(b).
By inheriting the skeleton's location and orientation, these panels transform unconstrained whitespace exploration into structured, routing-compatible synthesis-space planning.

\noindent\textbf{Specification-Informed Detour Demand Estimation.}
The required synthesis capacity depends on the \emph{optical path compensation needed by each net} and the geometric primitive used to realize it.
For each net $n_{k,j}$, \name estimates the optical path length $\widehat{\mathrm{OPL}}_{k,j}$ from its provisional routing track using analytical straight-waveguide and bend models, including contributions from crossing arrays.
The additional optical path length required to satisfy the group matching target is
\begin{equation}
\label{eq:path_response_and_residual}
\Delta\mathrm{OPL}_{k,j}
=
\mathrm{OPL}_{k}^{*}
-
\widehat{\mathrm{OPL}}_{k,j},
\end{equation}
where $\mathrm{OPL}_{k}^{*}$ is determined from the longest estimated optical path in the group with an additional compensation margin.

\noindent\textbf{Joint PSR Placement and Analytical Detour Synthesis.}
The central challenge is that \emph{synthesis requirements and resource availability are coupled}: the required PSR footprint depends on the target OPL compensation and detour primitive, while the available panel dimensions constrain the realizable geometry.
\name therefore jointly determines \emph{which parametric primitive to use}, \emph{where to place its PSR}, and \emph{how to synthesize the detour} within the available space (Fig.~\ref{fig:framework}(b)).

Candidate panels are searched in decreasing area, with accordion and trombone detours analytically constructed from the required OPL compensation, bending constraints, and available routing space.
For example, an accordion detour determines its loop count and straight-segment lengths by accounting for the optical path contributions of straight waveguides and bends.
Crucially, \emph{detour selection adapts to the geometric freedom of the host routing track}.
For port-connected tracks, \name considers one-sided and alternating accordion patterns alongside a single-run trombone, prioritizing candidates with fewer bends subject to available longitudinal space.
For movable interior tracks, \name first redistributes routing tracks within the panel and updates their OPL compensation requirements, then attempts a single-run trombone followed by a single-lobe accordion if the former cannot be constructed or placed.
This adaptive selection supports diverse routing configurations, e.g., folded PIC layouts (Fig.~\ref{fig:layout}(b)).

Candidate detours are tested at different longitudinal positions along their host tracks, and the first placement passing routing-grid clearance checks is selected.
Accepted placements update the occupied routing resources, preventing conflicts with subsequent detours in the same panel.
If all candidate panels are exhausted without a feasible placement, the corresponding detour is omitted.

Successfully placed detours retain continuous geometric parameters for subsequent circuit-level refinement.
The matched routes are then materialized as connected straight-waveguide and bend components, including the preplanned crossing array, while remaining unrouted nets are completed through detailed A$^*$ routing.
The resulting $\mathcal{R}^{0}$ provides a specification-informed routing initialization with preserved geometric freedom for end-to-end inverse synthesis.

\subsection{Specification-Driven Differentiable Inverse Routing Synthesis}
\label{sec:inverse}

Constructive synthesis generates a DRC-legal routing initialization $\mathcal{R}^{0}$ that approximately realizes stage-wise forward-transmission targets.
However, local path matching cannot guarantee the intended end-to-end circuit response due to globally coupled interference, reflection, and resonance.
Rather than treating this discrepancy as a post-layout verification error, \name \emph{turns circuit-response mismatch into global physical synthesis feedback}, directly optimizing routing geometry toward the prescribed circuit functionality.

The key insight is that constructive synthesis has already resolved discrete routing decisions while deliberately preserving continuous geometric freedom within the PSRs.
With the discrete routing topology fixed, the original mixed discrete-continuous problem reduces to a compact, differentiable inverse synthesis problem:
\begin{equation}
\label{eq:inverse_refinement}
\boldsymbol{\Theta}^{*}
=
\underset{\boldsymbol{\Theta}\in\Omega_{\mathrm{PSR}}}{\arg\min}
\;
\mathcal{D}
\left(
\mathbf{S}_{\mathrm{ckt}}
\left(
\mathcal{R}^{\mathrm{para}}(\boldsymbol{\Theta});
\mathcal{R}^{\mathrm{disc}}
\right),
\mathbf{S}^{*}
\right),
\end{equation}
where $\boldsymbol{\Theta}=\{\boldsymbol{\theta}_{k,j}\}$ collects the continuous geometric parameters of the selected detour primitives, such as adjustable straight-segment lengths, and $\Omega_{\mathrm{PSR}}$ denotes their feasible parameter domain.
The primitive types, PSR placements, and routing topology remain fixed during refinement.
This \emph{globally coupled objective coordinates geometric adjustments across interconnected routes} to compensate for circuit interactions omitted by the constructive OPL-matching surrogate.

To evaluate $\mathbf{S}_{\mathrm{ckt}}$, \name extracts the post-layout circuit into interconnected physical primitives, including straight waveguides, bends, crossings, and original photonic devices.
Each component is represented by a wavelength-dependent complex S-parameter model, whose physical parameters depend on the routed geometry.
The differentiable circuit solver evaluates the complete bidirectional network, including transmission and reflection.
Gradients of the end-to-end circuit-response discrepancy are propagated through the circuit solver and component models to the adjustable detour parameters.
This \emph{circuit-in-the-loop inverse synthesis} enables routing geometry to be optimized directly against the prescribed circuit functionality.

\name jointly refines the continuous detour parameters using Adam to minimize the circuit-response discrepancy, as shown in Fig.~\ref{fig:framework}(c).
At each iteration, the updated straight-segment lengths modify the corresponding waveguide S-parameters, which are propagated through the differentiable circuit solver to evaluate the new end-to-end response and its gradients.
The routing topology, primitive types, and bend configurations remain fixed, while parameter bounds restrict geometric adjustments to the available synthesis space.
This optimization avoids repeated combinatorial routing and enables circuit-level response refinement across all coupled optical paths in parallel.

Here we use frequency-domain S-parameter simulation, while the formulation can accommodate other differentiable circuit-response models.
Scalable differentiable solvers~\cite{NP_TCAD2026_Gao} enable practical simulator-in-the-loop layout synthesis across large-scale PICs.

\subsubsection{Accelerated Simulation-in-the-Loop Refinement}

The constructive stage provides a close physical warm start, limiting circuit-level refinement to only 10–20 iterations across the evaluated benchmarks.
To reduce per-iteration cost, \name exploits the strong structural invariance across successive circuit solves. 
We reuse sparse symbolic factorization in the S-parameter solver, performing only numerical refactorization as component values change.
It also solves only for the sparse circuit observables required by the optimization objective, avoiding full-circuit evaluations.

\begin{figure}
    \centering
    \includegraphics[width=0.9\columnwidth]{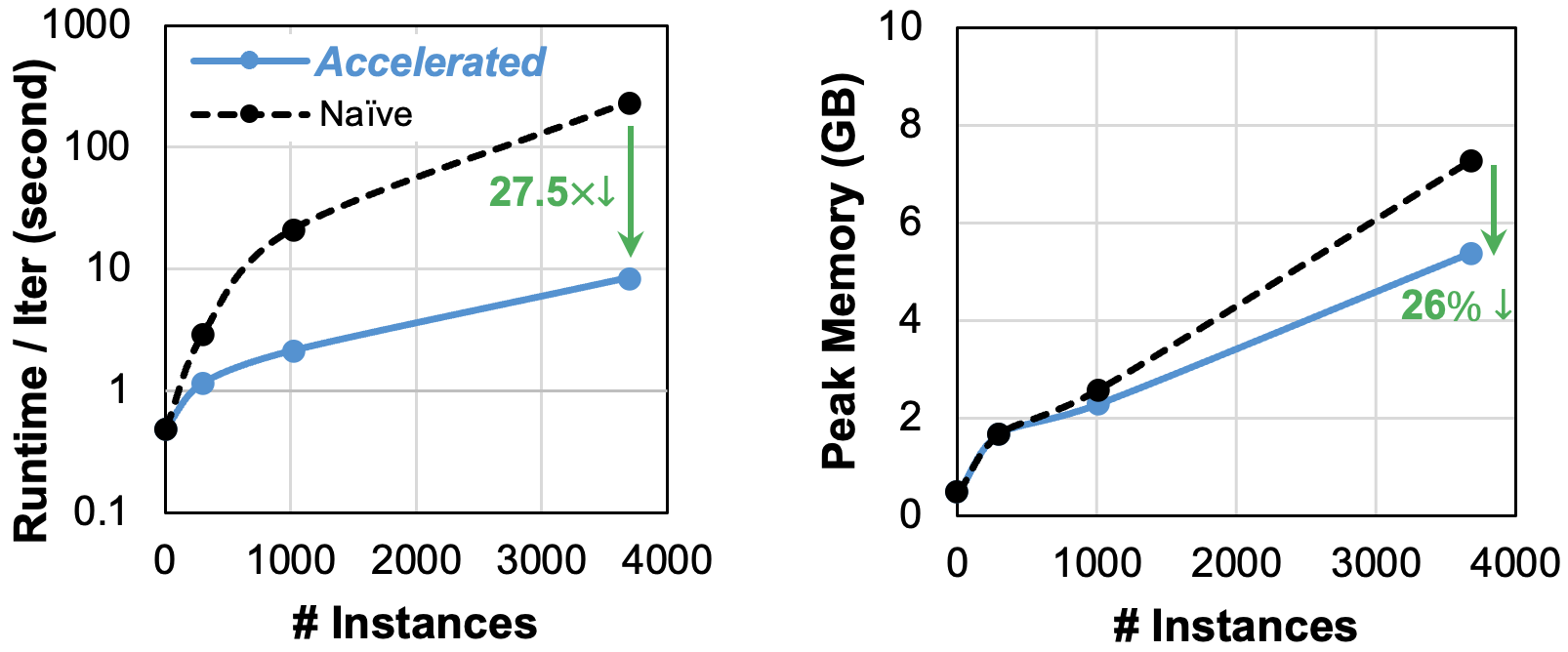}
    \vspace{-5pt}
    \caption{Our accelerated PIC circuit simulator achieves 27.5$\times$ faster runtime and 26\% less memory per inverse path refinement iteration on large PICs with thousands of instances.}
    \label{fig:sax_runtime}
     \vspace{-8pt}
\end{figure}

As shown in Fig.~\ref{fig:sax_runtime}, these optimizations become increasingly beneficial with circuit scale, achieving a $27.5\times$ runtime reduction and $26\%$ lower peak memory per refinement iteration for a large-scale 3,700-instance PIC relative to vanilla SAX.
Together, the specification-informed warm start and reuse-aware sparse-observable simulation reduce both the \emph{number} and \emph{cost} of refinement iterations, making full-circuit inverse routing synthesis practical at large PIC scales.

\section{Evaluation Results}
\label{sec:ExperimentalResults}

\subsection{Evaluation Setting}

\noindent\uline{\textbf{Platform}}.~
\name is implemented in Python on a Linux server with a 64-core AMD EPYC 9554 CPU and 768 GB memory.
Our differentiable S-parameter circuit simulator is adapted from SAX.

\begin{table}[t]
\centering
\caption{PIC benchmark statistics.
}
\vspace{-5pt}
\label{tab:benchmarks}
\resizebox{\columnwidth}{!}{
\setlength{\tabcolsep}{4pt}
\begin{tabular}{l*{10}{c}}
\hline
Benchmark
& \multicolumn{2}{c}{Clements}
& \multicolumn{2}{c}{Clements folded}
& \multicolumn{2}{c}{ADEPT}
& \multicolumn{2}{c}{Butterfly}
& \multicolumn{2}{c}{Butterfly-3D} \\
Size
& $8{\times}8$ & $16{\times}16$
& $8{\times}8$ & $16{\times}16$
& $8{\times}8$ & $16{\times}16$
& $8{\times}8$ & $16{\times}16$
& $8{\times}8$ & $16{\times}16$ \\
\hline
\#Nets      & 87 & 303 & 87 & 303 & 127 & 319 & 95 & 255 & 79 & 191 \\
\#Instances & 60 & 184 & 60 & 184 & 104 & 225 & 76 & 200 & 56 & 128 \\
Die $W{\times}H$ (mm)
& $5{\times}3$ & $9{\times}5$
& $8{\times}8$ & $8{\times}8$
& $7.5{\times}4$ & $14{\times}7$
& $5{\times}4$ & $6.5{\times}4$
& $12{\times}4$ & $16{\times}4$ \\
\hline
\end{tabular}
}
\vspace{-10pt}
\end{table}

\noindent\underline{\textbf{Benchmarks}}.~
In Table~\ref{tab:benchmarks}, we evaluate ten designs across four PIC benchmark families with distinct routing challenges.
\textbf{Clements}~\cite{NP_Optica2018_Clements} MZI meshes feature regular, approximately symmetric connectivity.
\textbf{ADEPT}~\cite{NP_DAC2022_Gu} circuits combine irregular crossings, multiport MMIs, and heterogeneous optical responses, challenging joint routing-resource planning and circuit-response synthesis.
\textbf{Butterfly/OFFT}~\cite{NP_ACSPhotonics2022_Feng,NP_NatureComm2022_Zhu} networks feature dense permutations and large path-length disparities, stressing crossing-array planning and parametric synthesis capacity.
\textbf{Butterfly-3D} extends OFFT to heterogeneous Si/SiN bilayer routing with interlayer escalator couplers, introducing layer-dependent propagation and bending constraints.
We evaluate multiple circuit scales to assess routing scalability and increasing circuit-level interactions.

\noindent\underline{\textbf{Simulation Settings}}.~
We evaluate post-layout circuit responses using our accelerated differentiable S-parameter simulator adapted from SAX~\cite{LaporteSAX}.
All waveguides, bends, crossings, and photonic devices are modeled using complex S-parameters.
The effective indices are $2.4$ and $2.35$ for 500nm Si straight waveguides and bends, respectively, and $1.70$ for both 800nm SiN waveguides and bends.
The minimum bending radii are $5\,\mu$m for Si and $20\,\mu$m for SiN.
We control the \textbf{reflection strength} of each component by adjusting the diagonal entries of its S-matrix.
Under \emph{normal reflection}, MZIs, heaters, and MMIs have $1\%$--$2\%$ power reflectivity, while other components have approximately $0.1\%$.
We use Adam for 20 refinement steps with learning-rate decay from $2\times10^{-4}$ to $2\times10^{-5}$.

\begin{figure*}[t]
    \centering

    \begin{subfigure}[t]{0.25\textwidth}
        \centering
        \includegraphics[width=\linewidth]{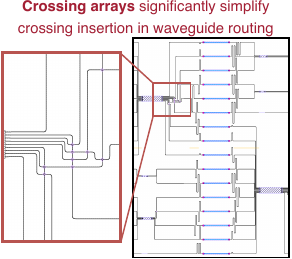}
        \caption{ }
        \label{fig:layout_a}
    \end{subfigure}
    \hfill
    \begin{subfigure}[t]{0.175\textwidth}
        \centering
        \includegraphics[width=\linewidth]{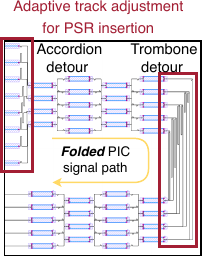}
        \caption{ }
        \label{fig:layout_b}
    \end{subfigure}
    \hfill
    \begin{subfigure}[t]{0.256\textwidth}
        \centering
        \includegraphics[width=\linewidth]{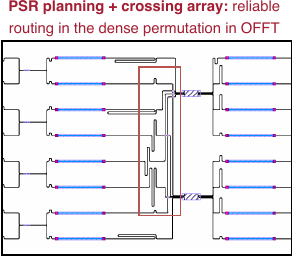}
        \caption{ }
        \label{fig:layout_c}
    \end{subfigure}
    \hfill
    \begin{subfigure}[t]{0.224\textwidth}
        \centering
        \includegraphics[width=\linewidth]{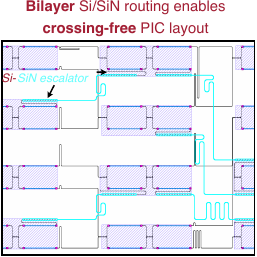}
        \caption{ }
        \label{fig:layout_d}
    \end{subfigure}
    \vspace{-8pt}
    \caption{(a) Crossing arrays significantly simplify the crossing insertion challenge in waveguide routing.
    (b) \name is able to automatically determine the suitable detour pattern in the routing synthesis region.
    (c) PSR planning and crossing array approaches enable \name to successfully handle routing in compact butterfly permutation regions with dense crossings.
    (d) In emerging bilayer PICs, \name can achieve Si/SiN routing with large SiN waveguide bending radius and heterogeneous Si/SiN path response matching.}
    \label{fig:layout}
    \vspace{-5pt}
\end{figure*}

\noindent\underline{\textbf{Evaluation Metrics}}.~%
We evaluate \name in terms of both physical-design quality and functional fidelity.
\uline{Physical-design metrics} include:
\ding{202}~\textbf{Design-rule violations} ($\#\mathrm{DRV}$), defined as the number of violations of the prescribed photonic layout rules.
DRC is performed using KLayout with the open-source SiEPIC design-rule deck~\cite{Chrostowski2019SiEPIC}.
\ding{203}~\textbf{Runtime} measures the wall-clock time of the complete routing-synthesis flow.
\ding{204}~\textbf{Maximum insertion loss} ($IL_{\max}$)~\cite{PICPR_TCAD_zhou2025lidar} reports the largest insertion loss among all optical paths, including device, propagation, bend, and crossing losses.
\uline{Functional-fidelity metrics} include:
\ding{205}~\textbf{Path-level phase mismatch}: for each matching group $\mathcal{G}_k$, we remove the optimal common phase offset $\alpha_k$ and compute residual phase error for net $j\in\mathcal{G}_k$ and overall RMS phase mismatch:
\begin{equation}
\small
\delta\phi_{k,j}
=
\operatorname{wrap}
\left(
\phi_{k,j}^{\mathrm{route}}
-
\phi_{k,j}^{*}
-
\alpha_k
\right),
~~
\mathrm{RMS}_{\mathrm{phase}}
=
\sqrt{
\frac{1}{N}
\sum_k
\sum_{j\in\mathcal{G}_k}
\delta\phi_{k,j}^{2}
},
\label{eq:phase_mismatch}
\vspace{-5pt}
\end{equation}
where $\phi_{k,j}^{\mathrm{route}}$ and $\phi_{k,j}^{*}$ are the routed and target phases; $\operatorname{wrap}(\cdot)$ maps phase to $[-\pi,\pi)$; and $N$ is the total number of evaluated nets.

\ding{206}~\textbf{End-to-end circuit S-parameter NMSE} ($S_{\mathrm{NMSE}}$) measures the discrepancy between the routed and schematic-level output responses across target wavelengths $\Lambda$:
\begin{equation}
\small
S_{\mathrm{NMSE}}
= \sum_{\lambda\in\Lambda}
\left\|
\mathbf{S}_{\mathrm{out}}^{\mathrm{route}}(\lambda)
-
\mathbf{S}_{\mathrm{out}}^{\mathrm{sch}}(\lambda)
\right\|_{F}^{2}\Big/ \sum_{\lambda\in\Lambda}
\left\|
\mathbf{S}_{\mathrm{out}}^{\mathrm{sch}}(\lambda)
\right\|_{F}^{2}.
\label{eq:s_nmse}
\end{equation}
We report NMSE both \emph{with and without power normalization (w/ PN, w/o PN)}.
The former emphasizes relative output amplitude and phase fidelity, while the latter additionally captures overall attenuation.

\noindent\underline{\textbf{Baselines}}.~
We compare \name against a third-party open-source PIC router~\cite{matres2026gdsfactory,kharel2025photonforge} and an internal path-length-matching baseline.
The third-party router represents route-first geometric compensation, inserting length-matching detours into available post-routing whitespace.
Because this approach may produce design-rule violations, its functional-fidelity results are reported alongside the corresponding DRV counts.
The internal baseline uses \name's constructive routing framework with geometric path-length matching and without inverse refinement, isolating the benefit of specification-driven synthesis over geometric matching.
This configuration reflects the matching objectives of prior PIC routers~\cite{PICPR_ICCAD_chuang2021chip,ICFPT_wang2025length}, without reproducing their complete routing algorithms.
We further evaluate \name's \emph{phase-aware constructive routing} without circuit-level inverse refinement in Table~\ref{tab:exp_reflection}.
This baseline accounts for the effective indices of straight waveguides and bends to match the optical path lengths.

\subsection{Main Result}

\begin{table*}[t]
\caption{Compare \name with geometry-centric baselines on various benchmarks in terms of insertion loss $IL_{max}$ (dB), runtime RT (s), \# of DRVs, phase mismatch error (degrees), and normalized MSE of circuit S-parameters with/without power normalization (PN).}
\vspace{-5pt}
\resizebox{0.999\textwidth}{!}{
\begin{tabular}{c|cccccc|cccccc|cccccc}
\hline \addlinespace[0.4ex]
 &
  \multicolumn{6}{c|}{Third-party open-source PIC router~\cite{matres2026gdsfactory, kharel2025photonforge}} &
  \multicolumn{6}{c|}{\name with path-length matching~\cite{PICPR_ICCAD_chuang2021chip,ICFPT_wang2025length}; w/o refinement} &
  \multicolumn{6}{c}{\textbf{\name}} \\ 
  \cmidrule(lr){2-7} \cmidrule(lr){8-13} \cmidrule(lr){14-19}\addlinespace[-0.3ex]
 &
   &
   &
  \cellcolor[HTML]{F0F3FA} &
  \cellcolor[HTML]{F0F3FA} &
  \multicolumn{2}{c|}{\cellcolor[HTML]{F0F3FA} $S_{NMSE}$} &
   &
   &
  \cellcolor[HTML]{F0F3FA} &
  \cellcolor[HTML]{F0F3FA} &
  \multicolumn{2}{c|}{\cellcolor[HTML]{F0F3FA}$S_{NMSE}$} &
   &
  \multicolumn{1}{c}{} &
  \cellcolor[HTML]{F0F3FA} &
  \cellcolor[HTML]{F0F3FA} &
  \multicolumn{2}{c}{\cellcolor[HTML]{F0F3FA}$S_{NMSE}$} \\
\multirow{-3}{*}{Benchmark} &
  \multirow{-2}{*}{$IL_{max}$} &
  \multirow{-2}{*}{RT (s)} &
  \multirow{-2}{*}{\cellcolor[HTML]{F0F3FA}\# DRV} &
  \multirow{-2}{*}{\cellcolor[HTML]{F0F3FA}$RMS_{phase}$} &
  \cellcolor[HTML]{F0F3FA}w/o PN &
  \cellcolor[HTML]{F0F3FA}w/ PN &
  \multirow{-2}{*}{$IL_{max}$} &
  \multirow{-2}{*}{RT (s)} &
  \multirow{-2}{*}{\cellcolor[HTML]{F0F3FA}\# DRV} &
  \multirow{-2}{*}{\cellcolor[HTML]{F0F3FA}$RMS_{phase}$} &
  \cellcolor[HTML]{F0F3FA}w/o PN &
  \cellcolor[HTML]{F0F3FA}w/ PN &
  \multirow{-2}{*}{$IL_{max}$} &
  \multicolumn{1}{c}{\multirow{-2}{*}{RT (s)}} &
  \multirow{-2}{*}{\cellcolor[HTML]{F0F3FA}\# DRV} &
  \multirow{-2}{*}{\cellcolor[HTML]{F0F3FA}$RMS_{phase}$} &
  \cellcolor[HTML]{F0F3FA}w/o PN &
  \cellcolor[HTML]{F0F3FA}w/ PN \\ \hline
Clements 8x8 &
  16.50 &
  4.23 &
  \cellcolor[HTML]{F0F3FA}3818 &
  \cellcolor[HTML]{F0F3FA}2.08 &
  \cellcolor[HTML]{F0F3FA}0.165 &
  \cellcolor[HTML]{F0F3FA}0.014 &
  16.76 &
  4.56 &
  \cellcolor[HTML]{F0F3FA}0 &
  \cellcolor[HTML]{F0F3FA}4.82 &
  \cellcolor[HTML]{F0F3FA}0.013 &
  \cellcolor[HTML]{F0F3FA}0.008 &
  16.76 &
  56.67 &
  \cellcolor[HTML]{F0F3FA}0 &
  \cellcolor[HTML]{F0F3FA}0.44 &
  \cellcolor[HTML]{F0F3FA}0.018 &
  \cellcolor[HTML]{F0F3FA}0.010 \\
Clements 16x16 &
  26.93 &
  11.16 &
  \cellcolor[HTML]{F0F3FA}8133 &
  \cellcolor[HTML]{F0F3FA}2.37 &
  \cellcolor[HTML]{F0F3FA}0.149 &
  \cellcolor[HTML]{F0F3FA}0.017 &
  27.58 &
  11.71 &
  \cellcolor[HTML]{F0F3FA}0 &
  \cellcolor[HTML]{F0F3FA}97.01 &
  \cellcolor[HTML]{F0F3FA}1.109 &
  \cellcolor[HTML]{F0F3FA}1.215 &
  27.58 &
  202.85 &
  \cellcolor[HTML]{F0F3FA}0 &
  \cellcolor[HTML]{F0F3FA}0.69 &
  \cellcolor[HTML]{F0F3FA}0.022 &
  \cellcolor[HTML]{F0F3FA}0.005 \\
Clements\_folded   8x8 &
  17.17 &
  8.25 &
  \cellcolor[HTML]{F0F3FA}10197 &
  \cellcolor[HTML]{F0F3FA}47.04 &
  \cellcolor[HTML]{F0F3FA}0.634 &
  \cellcolor[HTML]{F0F3FA}0.727 &
  17.30 &
  9.29 &
  \cellcolor[HTML]{F0F3FA}0 &
  \cellcolor[HTML]{F0F3FA}90.99 &
  \cellcolor[HTML]{F0F3FA}1.350 &
  \cellcolor[HTML]{F0F3FA}1.518 &
  17.30 &
  62.27 &
  \cellcolor[HTML]{F0F3FA}0 &
  \cellcolor[HTML]{F0F3FA}0.62 &
  \cellcolor[HTML]{F0F3FA}0.026 &
  \cellcolor[HTML]{F0F3FA}0.015 \\
Clements\_folded   16x16 &
  28.30 &
  12.33 &
  \cellcolor[HTML]{F0F3FA}21151 &
  \cellcolor[HTML]{F0F3FA}40.47 &
  \cellcolor[HTML]{F0F3FA}0.661 &
  \cellcolor[HTML]{F0F3FA}0.813 &
  28.92 &
  30.13 &
  \cellcolor[HTML]{F0F3FA}0 &
  \cellcolor[HTML]{F0F3FA}98.29 &
  \cellcolor[HTML]{F0F3FA}1.188 &
  \cellcolor[HTML]{F0F3FA}1.533 &
  28.93 &
  226.90 &
  \cellcolor[HTML]{F0F3FA}0 &
  \cellcolor[HTML]{F0F3FA}0.79 &
  \cellcolor[HTML]{F0F3FA}0.084 &
  \cellcolor[HTML]{F0F3FA}0.016 \\
ADEPT 8x8 &
  17.03 &
  7.98 &
  \cellcolor[HTML]{F0F3FA}5426 &
  \cellcolor[HTML]{F0F3FA}74.74 &
  \cellcolor[HTML]{F0F3FA}1.060 &
  \cellcolor[HTML]{F0F3FA}1.390 &
  17.13 &
  8.87 &
  \cellcolor[HTML]{F0F3FA}0 &
  \cellcolor[HTML]{F0F3FA}81.24 &
  \cellcolor[HTML]{F0F3FA}1.048 &
  \cellcolor[HTML]{F0F3FA}1.307 &
  17.13 &
  92.03 &
  \cellcolor[HTML]{F0F3FA}0 &
  \cellcolor[HTML]{F0F3FA}2.66 &
  \cellcolor[HTML]{F0F3FA}0.059 &
  \cellcolor[HTML]{F0F3FA}0.011 \\
ADEPT 16x16 &
  25.53 &
  19.64 &
  \cellcolor[HTML]{F0F3FA}10901 &
  \cellcolor[HTML]{F0F3FA}80.99 &
  \cellcolor[HTML]{F0F3FA}1.095 &
  \cellcolor[HTML]{F0F3FA}1.486 &
  26.09 &
  23.73 &
  \cellcolor[HTML]{F0F3FA}0 &
  \cellcolor[HTML]{F0F3FA}79.91 &
  \cellcolor[HTML]{F0F3FA}0.903 &
  \cellcolor[HTML]{F0F3FA}1.226 &
  26.10 &
  295.66 &
  \cellcolor[HTML]{F0F3FA}0 &
  \cellcolor[HTML]{F0F3FA}5.98 &
  \cellcolor[HTML]{F0F3FA}0.213 &
  \cellcolor[HTML]{F0F3FA}0.013 \\
Butterfly 8x8 &
  16.32 &
  7.02 &
  \cellcolor[HTML]{F0F3FA}16614 &
  \cellcolor[HTML]{F0F3FA}33.47 &
  \cellcolor[HTML]{F0F3FA}0.358 &
  \cellcolor[HTML]{F0F3FA}0.375 &
  16.68 &
  7.19 &
  \cellcolor[HTML]{F0F3FA}0 &
  \cellcolor[HTML]{F0F3FA}51.14 &
  \cellcolor[HTML]{F0F3FA}1.211 &
  \cellcolor[HTML]{F0F3FA}1.485 &
  16.68 &
  71.16 &
  \cellcolor[HTML]{F0F3FA}0 &
  \cellcolor[HTML]{F0F3FA}0.48 &
  \cellcolor[HTML]{F0F3FA}0.088 &
  \cellcolor[HTML]{F0F3FA}0.006 \\
Butterfly 16x16 &
  27.08 &
  18.42 &
  \cellcolor[HTML]{F0F3FA}40767 &
  \cellcolor[HTML]{F0F3FA}49.37 &
  \cellcolor[HTML]{F0F3FA}0.841 &
  \cellcolor[HTML]{F0F3FA}1.259 &
  27.28 &
  20.33 &
  \cellcolor[HTML]{F0F3FA}0 &
  \cellcolor[HTML]{F0F3FA}40.81 &
  \cellcolor[HTML]{F0F3FA}0.250 &
  \cellcolor[HTML]{F0F3FA}0.174 &
  27.29 &
  204.25 &
  \cellcolor[HTML]{F0F3FA}0 &
  \cellcolor[HTML]{F0F3FA}2.50 &
  \cellcolor[HTML]{F0F3FA}0.160 &
  \cellcolor[HTML]{F0F3FA}0.010 \\
Butterfly\_3d 8x8 &
  12.54 &
  10.49 &
  \cellcolor[HTML]{F0F3FA}7070 &
  \cellcolor[HTML]{F0F3FA}33.47 &
  \cellcolor[HTML]{F0F3FA}0.358 &
  \cellcolor[HTML]{F0F3FA}0.375 &
  12.73 &
  12.88 &
  \cellcolor[HTML]{F0F3FA}0 &
  \cellcolor[HTML]{F0F3FA}43.45 &
  \cellcolor[HTML]{F0F3FA}0.788 &
  \cellcolor[HTML]{F0F3FA}1.048 &
  12.73 &
  67.84 &
  \cellcolor[HTML]{F0F3FA}0 &
  \cellcolor[HTML]{F0F3FA}1.09 &
  \cellcolor[HTML]{F0F3FA}0.078 &
  \cellcolor[HTML]{F0F3FA}0.012 \\
Butterfly\_3d 16x16 &
  15.19 &
  23.02 &
  \cellcolor[HTML]{F0F3FA}15377 &
  \cellcolor[HTML]{F0F3FA}52.82 &
  \cellcolor[HTML]{F0F3FA}1.131 &
  \cellcolor[HTML]{F0F3FA}1.915 &
  15.77 &
  72.28 &
  \cellcolor[HTML]{F0F3FA}0 &
  \cellcolor[HTML]{F0F3FA}43.57 &
  \cellcolor[HTML]{F0F3FA}0.596 &
  \cellcolor[HTML]{F0F3FA}0.734 &
  15.78 &
  204.49 &
  \cellcolor[HTML]{F0F3FA}0 &
  \cellcolor[HTML]{F0F3FA}0.64 &
  \cellcolor[HTML]{F0F3FA}0.072 &
  \cellcolor[HTML]{F0F3FA}0.007 \\\hline
Geo-mean &
  19.49 &
  10.89 &
  \cellcolor[HTML]{F0F3FA}11130 &
  \cellcolor[HTML]{F0F3FA}26.42 &
  \cellcolor[HTML]{F0F3FA}0.521 &
  \cellcolor[HTML]{F0F3FA}0.398 &
  19.84 &
  14.56 &
  \cellcolor[HTML]{F0F3FA}0 &
  \cellcolor[HTML]{F0F3FA}50.47 &
  \cellcolor[HTML]{F0F3FA}0.562 &
  \cellcolor[HTML]{F0F3FA}0.613 &
  19.84 &
  124.45 &
  \cellcolor[HTML]{F0F3FA}0 &
  \cellcolor[HTML]{F0F3FA}1.07 &
  \cellcolor[HTML]{F0F3FA}0.062 &
  \cellcolor[HTML]{F0F3FA}0.010 \\
Ratio &
  0.98 &
  0.09 &
  \cellcolor[HTML]{F0F3FA}- &
  \cellcolor[HTML]{F0F3FA}24.69 &
  \cellcolor[HTML]{F0F3FA}8.40 &
  \cellcolor[HTML]{F0F3FA}39.80 &
  1.00 &
  0.12 &
  \cellcolor[HTML]{F0F3FA}- &
  \cellcolor[HTML]{F0F3FA}47.17 &
  \cellcolor[HTML]{F0F3FA}9.06 &
  \cellcolor[HTML]{F0F3FA}61.30 &
  1.00 &
  1.00 &
  \cellcolor[HTML]{F0F3FA}- &
  \cellcolor[HTML]{F0F3FA}1.00 &
  \cellcolor[HTML]{F0F3FA}1.00 &
  \cellcolor[HTML]{F0F3FA}1.00 \\ \hline
\end{tabular}
}
\label{tab:main_result}
\vspace{-10pt}
\end{table*}

\begin{figure}
    \centering
    \includegraphics[width=0.99\columnwidth]{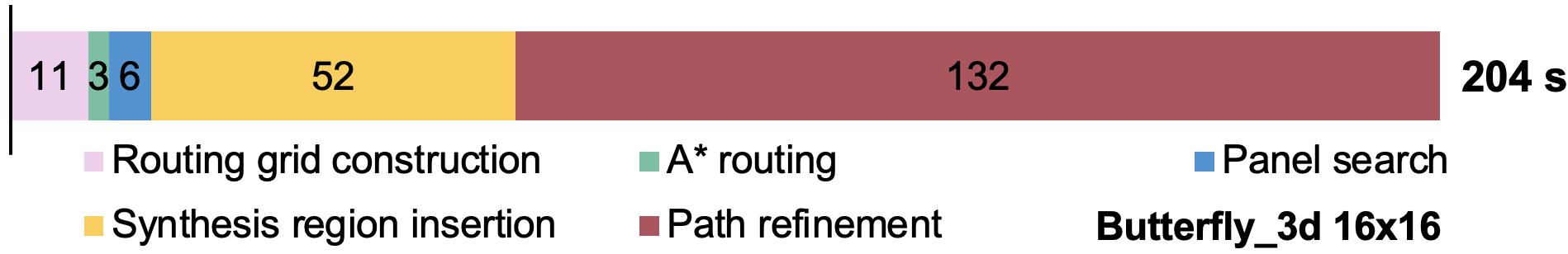}
    \vspace{-10pt}
    \caption{Runtime breakdown of \name on Butterfly\_3d 16$\times$16.}
    \label{fig:runtime}
     \vspace{-10pt}
\end{figure}

\noindent\textbf{Circuit-response fidelity.}
Table~\ref{tab:main_result} demonstrates that \name substantially improves functional fidelity across all ten benchmarks.
It achieves a geometric-mean phase mismatch of only $1.07^{\circ}$, representing $24.69\times$ and $47.17\times$ reductions over the third-party router and path-length matching, respectively.
More importantly, \name reduces power-normalized circuit-response $S_{\mathrm{NMSE}}$ to $0.010$, a $61.3\times$ improvement over path-length matching.
These results demonstrate that \emph{end-to-end circuit-response optimization achieves functional fidelity beyond local geometric path matching}.

\noindent\textbf{Physical design quality and efficiency.}~
\name achieves zero KLayout-reported DRVs across all benchmarks while maintaining insertion loss comparable to both baselines.
In contrast, the third-party route-first baseline produces numerous DRVs, highlighting the importance of reserving synthesis capacity before detailed routing.
Despite circuit-level refinement, \name completes every benchmark within five minutes, with a geometric-mean runtime of $124.45$~s.
As shown in Fig.~\ref{fig:runtime}, inverse refinement dominates the runtime of Butterfly-3D $16\times16$.
Given our accelerated simulation (Fig.~\ref{fig:sax_runtime}), this cost remains practical for large-scale PIC physical design.

\noindent\textbf{Performance across diverse routing regimes.}~
The benchmark results demonstrate that \name remains effective across substantially different physical design conditions.
Regular \uline{Clements} meshes achieve very low $\mathrm{RMS}{\mathrm{phase}}$ values of $0.44^{\circ}$--$0.79^{\circ}$. 
More \uline{challenging ADEPT} circuits (Fig.~\ref{fig:layout_a}), which combine nonuniform crossings with multi-port couplers and stronger path-dependent response variation, are also successfully handled by \name, with $\mathrm{RMS}_{\mathrm{phase}}$ maintained at $2.66^{\circ}$ and $5.98^{\circ}$ for the $8\times8$ and $16\times16$ designs.
The \uline{folded Clements} layouts in Fig.~\ref{fig:layout_b} further demonstrate adaptive detour synthesis under nonuniform port orientations and constrained routing geometry, supporting realistic PIC floorplans and optical I/O packaging.
For the \uline{Butterfly/OFFT} benchmarks, \name successfully accommodates the large path disparities and dense permutation routing through coordinated crossing and PSR planning in Fig.~\ref{fig:layout_c}.
The \uline{heterogeneous Butterfly-3D} (Fig.~\ref{fig:layout_d}) further demonstrates the flexibility of \name across multiple routing layers: moving crossing paths to the Si/SiN bilayer eliminates in-plane crossings and reduces $IL_{\max}$ from $16.68$ to $12.73$~dB for the $8\times8$ circuit and from $27.29$ to $15.78$~dB for the $16\times16$ circuit, demonstrating the benefit of crossing-free
bilayer routing in preserving the overall transmitted signal.

\subsection{Ablation Studies and Extended Analysis}
\begin{figure}
    \centering
    \includegraphics[width=0.99\columnwidth]{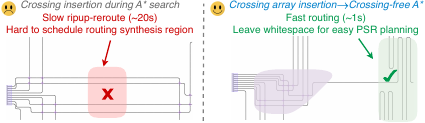}
    \vspace{-10pt}
    \caption{\emph{Left}: Conventional A* inserts crossings during search, causing costly rip-up-and-reroute and failing to place PSRs. 
    \emph{Right}:
    Our crossing-array-first strategy enables crossing-free A* routing, reducing runtime while preserving whitespace for efficient PSR planning.}
    \label{fig:cross}
     \vspace{-5pt}
\end{figure}

\noindent\textbf{Necessity of circuit-level inverse refinement even with phase-aware constructive routing.}~
Table~\ref{tab:exp_reflection} compares \name against its \emph{phase-aware constructive routing baseline}, which performs effective-index-aware OPL matching without circuit-level inverse refinement.
Although this baseline approximately satisfies local phase-matching objectives, it cannot fully capture the globally coupled circuit response.
Under normal reflection, scaling ADEPT from $8\times8$ to $16\times16$ increases the baseline power-normalized $S_{\mathrm{NMSE}}$ from $3.45\times10^{-2}$ to $1.36\times10^{-1}$.
Circuit-level refinement reduces phase mismatch by $2.6\times$-$5.0\times$ and $S_{\mathrm{NMSE}}$ by $1.6\times$--$10.5\times$ across zero, normal, and strong reflection settings.
Even under strong reflection ($4\%$--$6\%$), refinement reduces the $16\times16$ phase mismatch from $23.56^{\circ}$ to $9.05^{\circ}$.
These results establish the benefit of \emph{end-to-end response optimization beyond local phase-aware matching}, even without reflections, with increasing importance in deeper, more reflective PICs.

\noindent\textbf{Benefit of crossing-array planning.}~
Figure~\ref{fig:cross} shows that planning crossings collectively before detailed routing avoids rip-up-and-reroute and whitespace fragmentation caused by dynamic crossing insertion in conventional A$^*$ search.
By compacting required crossings into structured arrays, \name reduces the remaining problem to crossing-free routing, cutting runtime from $20$~s to $1$~s in the illustrated case while preserving space for PSR placement.
This validates the \emph{global planning principle}: resolving shared topological decisions before individual routes commit physical resources improves routing efficiency and preserves functional synthesis capacity.

\begin{table}[!t]
\centering
\caption{
Ablation of circuit-level inverse refinement under increasing bidirectional coupling. 
The phase-aware constructive routing ("\emph{w/o Refinement}") provides the OPL/phase matching initialization, while end-to-end differentiable refinement ("\emph{w/ Refinement}") closes residual circuit-response mismatch.
\emph{PN}: power normalization.
}
\vspace{-5pt}
\resizebox{\columnwidth}{!}{
\begin{tabular}{|c|c|cc|cc|}
\hline
\multirow{2}{*}{Benchmarks} &
  \multirow{2}{*}{\begin{tabular}[c]{@{}c@{}}Reflection \\      strength\end{tabular}} &
  \multicolumn{2}{c|}{w/o Refinement} &
  \multicolumn{2}{c|}{w/ Refinement} \\ \cline{3-6} 
&        & $RMS_{phase} \downarrow$   & $S_{NMSE} \downarrow$ (w/ PN) & $RMS_{phase} \downarrow$  & $S_{NMSE} \downarrow$ (w/ PN) \\ \hline
\multirow{3}{*}{\begin{tabular}[c]{@{}c@{}}ADEPT\\      8$\times$8\end{tabular}}   & \cellcolor[HTML]{F0F3FA}Zero   & \cellcolor[HTML]{F0F3FA}1.45  & \cellcolor[HTML]{F0F3FA}2.09E-03      & \cellcolor[HTML]{F0F3FA}\textbf{0.43} & \cellcolor[HTML]{F0F3FA}\textbf{5.21E-04} \\ \cline{2-6} 
& \cellcolor[HTML]{D5DEEF}Normal & \cellcolor[HTML]{D5DEEF}13.27 & \cellcolor[HTML]{D5DEEF}3.45E-02      & \cellcolor[HTML]{D5DEEF}\textbf{2.66} & \cellcolor[HTML]{D5DEEF}\textbf{1.09E-02} \\ \cline{2-6} 
& \cellcolor[HTML]{B1C9EF}Strong & \cellcolor[HTML]{B1C9EF}15.64 & \cellcolor[HTML]{B1C9EF}5.50E-02      & \cellcolor[HTML]{B1C9EF}\textbf{5.62} & \cellcolor[HTML]{B1C9EF}\textbf{2.19E-02} \\ \hline
\multirow{3}{*}{\begin{tabular}[c]{@{}c@{}}ADEPT\\      16$\times$16\end{tabular}} & \cellcolor[HTML]{F0F3FA}Zero   & \cellcolor[HTML]{F0F3FA}3.02  & \cellcolor[HTML]{F0F3FA}3.83E-03      & \cellcolor[HTML]{F0F3FA}\textbf{0.85} & \cellcolor[HTML]{F0F3FA}\textbf{2.37E-03} \\ \cline{2-6} 
& \cellcolor[HTML]{D5DEEF}Normal & \cellcolor[HTML]{D5DEEF}20.81 & \cellcolor[HTML]{D5DEEF}1.36E-01      & \cellcolor[HTML]{D5DEEF}\textbf{5.98} & \cellcolor[HTML]{D5DEEF}\textbf{1.30E-02} \\ \cline{2-6} 
& \cellcolor[HTML]{B1C9EF}Strong & \cellcolor[HTML]{B1C9EF}23.56 & \cellcolor[HTML]{B1C9EF}1.87E-01      & \cellcolor[HTML]{B1C9EF}\textbf{9.05} & \cellcolor[HTML]{B1C9EF}\textbf{6.36E-02}  \\ \hline
\end{tabular}
}
\label{tab:exp_reflection}
\vspace{-10pt}
\end{table}

\begin{table}[!t]
\centering
\caption{Fabrication-aware routing path refinement effectively compensates for fabrication-induced deviations, substantially reducing phase mismatch and NMSE of circuit S-parameters. 
}
\vspace{-5pt}
\resizebox{\columnwidth}{!}{
\begin{tabular}{|c|cc|cc|}
\hline
\multirow{2}{*}{Benchmark} & \multicolumn{2}{c|}{Nominal routing \& fab-aware eval.} & \multicolumn{2}{c|}{w/ Fab-aware   refinement} \\ \cline{2-5} 
                   & $RMS_{phase} \downarrow$   & $S_{NMSE} \downarrow$ (w/ PN) & $RMS_{phase} \downarrow$           & $S_{NMSE} \downarrow$ (w/ PN)     \\ \hline
Clements 8$\times$8      & 58.36 & 8.73E-01      & \textbf{1.79} & \textbf{2.30E-02} \\ \hline
ADEPT 8$\times$8         & 57.26 & 7.57E-01      & \textbf{3.93} & \textbf{2.83E-03} \\ \hline
Butterfly 8$\times$8     & 40.74 & 5.74E-01      & \textbf{7.37} & \textbf{1.07E-02} \\ \hline
Butterfly 3d\_8$\times$8 & 37.96 & 8.82E-01      & \textbf{3.39} & \textbf{9.55E-02} \\ \hline
\end{tabular}
}
\label{tab:exp_postfab}
\vspace{-5pt}
\end{table}

\noindent\textbf{Fabrication-aware response compensation.}~
Fabrication-induced device deviations can introduce residual phase errors even after lithography correction, particularly in sensitive inverse-designed structures~\cite{zhou2026prismphotonicsinformedinverselithography,DAC_zhou2026end}.
To investigate fabrication-aware routing, we inject residual phase errors into device responses to emulate post-fabrication nominal errors and optimize the reserved routing parameters against the perturbed circuit model.
This evaluates the potential of \name to compensate for fabrication-induced response mismatch under nominal cases when fabrication-conditioned device models are available.

In Table~\ref{tab:exp_postfab}, the modeled perturbations increase $\mathrm{RMS}_{\mathrm{phase}}$ to $37.96^{\circ}$--$58.36^{\circ}$ and power-normalized $S_{\mathrm{NMSE}}$ to $0.574$--$0.882$.
Fabrication-aware refinement reduces these errors to $1.79^{\circ}$--$7.37^{\circ}$ and $2.83\times10^{-3}$--$9.55\times10^{-2}$, respectively.
These results demonstrate that \emph{reserved routing degrees of freedom can serve as passive circuit-level response-compensation resources}, extending specification-driven routing toward nominal fab-error-aware physical design.

\section{Conclusion}
\label{sec:Conclusion}

We presented \name, a specification-driven inverse routing synthesis framework that advances PIC routing from connectivity-first geometric construction to circuit-response-driven physical synthesis. 
By combining constructive routing synthesis with differentiable end-to-end circuit-response-driven path refinement, \name bridges the geometry-to-physics, net-to-circuit, and local-to-global synthesis gaps while retaining scalability through a compact continuous refinement space. 
We further show that reserved routing degrees of freedom can passively compensate residual fabrication-induced errors. 
More fundamentally, \name turns routing freedom from a geometric constraint into a physical synthesis resource, enabling routing to be synthesized from desired circuit behavior for functionally faithful physical design of large, heterogeneous, and complex PICs.



\end{document}